\documentclass[twocolumn]{aastex631}
\usepackage{amsmath}

\usepackage{booktabs}
\usepackage{tabularx}
\usepackage{threeparttable}
\usepackage{multirow}
\begin{document}

\title{The transition from supernova- to AGN-feedback dominated phase in CROCODILE simulation}

\author[0009-0007-7716-1290]{Daisuke Nishihama}
\affiliation{Theoretical Astrophysics, Department of Earth and Space Science, Graduate School of Science, The University of Osaka, 1-1 Machikaneyama, Toyonaka, Osaka, 560-0043, Japan}
\email{nishihama@astro-osaka.jp}

\author[0000-0002-5712-6865]{Yuri Oku}
\affiliation{Theoretical Astrophysics, Department of Earth and Space Science, Graduate School of Science, The University of Osaka, 1-1 Machikaneyama, Toyonaka, Osaka, 560-0043, Japan}
\email{oku@astro-osaka.jp}

\author[0000-0003-3467-6079]{Daisuke Toyouchi}
\affiliation{Theoretical Astrophysics, Department of Earth and Space Science, Graduate School of Science, The University of Osaka, 1-1 Machikaneyama, Toyonaka, Osaka, 560-0043, Japan}

\author[0000-0001-7457-8487]{Kentaro Nagamine}
\affiliation{Theoretical Astrophysics, Department of Earth and Space Science, Graduate School of Science, The University of Osaka, 1-1 Machikaneyama, Toyonaka, Osaka, 560-0043, Japan}
\affiliation{Theoretical Joint Research, Forefront Research Center, The University of Osaka, 1-1 Machikaneyama, Toyonaka, Osaka 560-0043, Japan}
\affiliation{Kavli IPMU (WPI), UTIAS, The University of Tokyo, Kashiwa, Chiba 277-8583, Japan}
\affiliation{Department of Physics and Astronomy, University of Nevada, Las Vegas, 4505 S. Maryland Pkwy, Las Vegas, NV 89154-4002, USA}
\affiliation{Nevada Center for Astrophysics, University of Nevada, Las Vegas, 4505 S. Maryland Pkwy, Las Vegas, NV 89154-4002, USA}

\author[0009-0005-1273-0742]{Yuto Kuwayama}
\affiliation{Theoretical Astrophysics, Department of Earth and Space Science, Graduate School of Science, The University of Osaka, 1-1 Machikaneyama, Toyonaka, Osaka, 560-0043, Japan}


\begin{abstract}
    Reproducing observed supermassive black hole (BH) masses is essential for assessing active galactic nucleus (AGN) feedback in cosmological simulations, as they set the feedback energy budget. We calibrate the BH accretion model in the cosmological simulation CROCODILE and study when and how AGN feedback overtakes supernova (SN) feedback over cosmic history. Following the progenitors of 1751 halos with present-day masses of $M_{\rm 200c}=10^{11.5}$--$10^{14}M_\odot$, we find BHs remain near the seed mass until the halo reaches a critical mass of $M_{\rm 200c}\simeq10^{11.8}M_\odot$ and then grow rapidly. As more halos exceed this mass, AGN feedback begins to suppress the cosmic star formation rate density at $z \lesssim 2.2$ and the stellar content of halos above $M_{\rm 200c}\simeq10^{11.7}M_\odot$, relative to a run without BHs. The median AGN-to-SN energy injection ratio exceeds unity when halos reach a nearly universal mass of $M_{\rm 200c}\simeq10^{12.2}$--$10^{12.3}M_\odot$. This transition from SN- to AGN-dominated energy injection occurs earlier in more massive halos: $z \simeq 1.2$ and $2.1$ for present-day masses of $10^{12.5}$--$10^{13}M_\odot$ and $10^{13}$--$10^{14}M_\odot$, respectively. For present-day masses of $10^{12}$--$10^{12.5}M_\odot$, the ratio instead saturates at $\simeq 0.25$, yet star formation rates are suppressed to about one-third of those without BHs. Galaxies do not enter the green valley until their cumulative BH energy exceeds $\simeq7$ times the binding energy of the halo gas, consistent with a previously proposed empirical criterion. These results show that AGN feedback takes over from SN feedback as the main regulator of galaxy formation in halos above $\sim10^{12}M_\odot$, where rapid BH growth, AGN-dominated energy injection, and the energy needed to enter the green valley are reached in this order.
\end{abstract}

\keywords{galaxies: evolution -- galaxies: active -- galaxies: formation -- black hole physics -- methods: numerical -- hydrodynamics}


\section{Introduction} \label{sec:intro}

Only a small fraction of baryons within dark matter halos is converted into stars, and this fraction peaks in halos of $\sim 10^{12}\,M_\odot$ over a broad range of redshifts \citep{behrooziAverageStarFormation2013, mosterGalacticStarFormation2013, leauthaudNEWCONSTRAINTSEVOLUTION2011, behrooziUNIVERSEMACHINECorrelationGalaxy2019, shuntovCOSMOS2020CosmicEvolution2022, paquereauTracingGalaxyhaloConnection2025}. 
The low efficiency of galaxy formation in low-mass halos is usually attributed to feedback from massive stars and supernovae (SNe). In contrast, feedback from active galactic nuclei (AGN), powered by gas accretion onto central supermassive black holes (BHs), is required to quench star formation and reduce gas fractions \citep{somervillePhysicalModelsGalaxy2015, crainHydrodynamicalSimulationsGalaxy2023}. 
Indeed, AGN in massive elliptical galaxies launch powerful radio jets whose mechanical power is comparable to that required to offset radiative cooling of the surrounding hot gas \citep{mcnamaraHeatingHotAtmospheres2007, fabianObservationalEvidenceActive2012}. 
In cosmological hydrodynamic simulations, both processes must be efficient to reproduce the observed properties of galaxy populations such as color bimodality and gas fractions in massive halos \citep{crainEAGLESimulationsGalaxy2015, vogelsbergerPropertiesGalaxiesReproduced2014, weinbergerSimulatingGalaxyFormation2017, pillepichSimulatingGalaxyFormation2018, nelsonFirstResultsIllustrisTNG2018, daveSIMBACosmologicalSimulations2019, oppenheimerFeedbackSupermassiveBlack2020}. 
For example, without AGN feedback, the central galaxies in halos of a few $10^{12}\,M_\odot$ become more than twice as massive in the IllustrisTNG simulation  \citep{pillepichSimulatingGalaxyFormation2018}. 
This division of roles raises the question of when, and in which halos, AGN feedback takes over from SN feedback as the dominant regulator of galaxy formation.

Several studies have directly compared the energy injected by SN and AGN feedback in cosmological simulations \citep{weinbergerSupermassiveBlackHoles2018, mitchellGalacticOutflowRates2020, daviesQuenchingMorphologicalEvolution2020, medlockQuantifyingBaryonicFeedback2025, orenCosmicBaryonCycle2026}. They consistently find that SN feedback dominates at early times and in low-mass halos, whereas AGN feedback dominates at later times in more massive halos. However, the halo mass of this transition ranges from $\sim 10^{11}$ to $\sim 10^{12.7}\,M_\odot$. This transition mass depends on the details of the feedback model and on whether the analysis counts the thermal AGN feedback energy, which may be largely radiated away \citep{weinbergerSupermassiveBlackHoles2018, daviesQuenchingMorphologicalEvolution2020, orenCosmicBaryonCycle2026}.
In the EAGLE simulation, for example, larger values of viscosity parameter $C_{\rm visc}$ of the accretion model delay BH growth and, by extension, the onset of quenching by AGN feedback \citep{crainEAGLESimulationsGalaxy2015}. 
Although the subgrid models of BH growth are calibrated against observations such as the local BH scaling relations \citep{boothCosmologicalSimulationsGrowth2009, duboisDancingDarkGalactic2014, schayeEAGLEProjectSimulating2015, pillepichSimulatingGalaxyFormation2018}, the resulting BH populations differ considerably among simulations. \citet{habouzitSupermassiveBlackHoles2021} compared six large cosmological simulations and found that the shape and normalization of the BH mass--stellar mass relation vary from simulation to simulation. Most of these simulations also overproduce BHs with $M_{\rm BH} > 10^{9}\,M_\odot$ compared with the local BH mass function. Only models with BH masses consistent with the observed BH scaling relations \citep{kormendyCoevolutionNotSupermassive2013, reinesRelationsCentralBlack2015, sahuBlackHoleMass2019} can properly determine the transition epoch from SN to AGN feedback.

The onset of efficient BH growth is, in turn, regulated by stellar feedback. When galaxies are still of low mass, feedback from SNe and young stars repeatedly removes gas from their centers, thereby stunting BH growth. 
BHs therefore begin to grow rapidly only when this gas removal becomes inefficient, and 
a bulge or stellar mass of $\sim 10^{9}$--$10^{10}\,M_\odot$ is achieved \citep{duboisBlackHoleEvolution2015, habouzitBlossomsBlackHole2017, angles-alcazarBlackHolesFIRE2017}.
It has also been associated with a halo mass of $\sim 10^{12}\,M_\odot$, above which a hot circumgalactic medium (CGM) confines the SN-driven outflows \citep{dekelGalaxyBimodalityDue2006,bowerDarkNemesisGalaxy2017, lapinerCompactiondrivenBlackHole2021}.

\citet{byrneStellarFeedbackregulatedBlack2023} compared such candidate thresholds in a suite of FIRE zoom-in simulations without AGN feedback. They found that BH masses increased sharply once the stellar surface density within the central kiloparsec exceeded $\approx 10^{9.5}\,M_\odot\,{\rm kpc}^{-2}$. Above this density, stellar feedback can no longer eject gas from the nuclear region against gravity. Constant thresholds in halo mass, stellar mass, and the depth of the central gravitational potential were also typically crossed within $\sim 0.1$ Hubble time of the onset. They noted that the threshold surface density is similar to the value above which observed galaxies quench, linking the onset of BH growth to galaxy quenching. They also suggested that the inefficiency of stellar feedback above this threshold may help explain why AGN feedback appears most important in galaxies above the characteristic luminosity $L^\ast$.  In their simulations, however, the BHs do not act on their hosts, because the BH growth is computed in post-processing. Because BH growth is slow before the threshold is crossed, they hypothesized that AGN feedback would not significantly change the transition to rapid BH growth. They noted that simulations with direct AGN feedback are needed to test this hypothesis. Such simulations would also show how AGN feedback affects quenching and to what extent the stellar mass scale of the onset is imprinted on galaxy populations. Moreover, their timing analysis is limited to eight of their 16 zoom-in simulations that undergo the transition.

Once BHs grow rapidly, the energy they inject can exceed the binding energy of the halo gas. \citet{boothDarkMatterHaloes2010} used cosmological simulations in which BHs regulate their own growth through AGN feedback \citep{boothCosmologicalSimulationsGrowth2009}. They showed that the resulting BH masses are set by the balance between the cumulative energy injected by the BHs and the binding energy of their host halos. Both simulations and observations link the quenching of central galaxies to the cumulative energy output of the BH, which is traced by its mass \citep{terrazasQuiescenceCorrelatesStrongly2016, oppenheimerFeedbackSupermassiveBlack2020, daviesQuenchingMorphologicalEvolution2020, terrazasRelationshipBlackHole2020, piotrowskaQuenchingStarFormation2022, bluckFundamentalSignatureStar2023}. 
\citet{chenQuenchingContestGalaxy2020} turned this link into a quantitative criterion. In their semi-empirical model, central galaxies enter the green valley when the cumulative effective energy radiated by their BH reaches $\approx 4$ times the binding energy of their halo gas. The model was built to reproduce the structural relations of star-forming and quenched galaxies in SDSS and CANDELS. Because galaxies with larger radii at fixed stellar mass host smaller BHs, they must grow to higher stellar masses to meet this criterion. The criterion thus explains the sloping boundaries between star-forming and quenched galaxies in structural diagrams from $z \sim 3$ to the present. In their model, however, the BH masses are not grown by accretion but are assigned based on scaling relations with the central stellar surface density. The effective energy is assumed to be 1 percent of the BH rest-mass energy, and the energy from SNe is neglected. A model that follows both the BH and SN energies is desired to test whether individual galaxies leave the star-forming main sequence once their BHs have injected this energy. Such a model can also show whether the BH energy injection exceeds that of SNe.

The studies of \citet{byrneStellarFeedbackregulatedBlack2023} and \citet{chenQuenchingContestGalaxy2020} thus describe two consecutive steps of the transition from SN to AGN feedback. The first is the onset of rapid BH growth, and the second is the accumulation of the BH energy needed for the host to enter the green valley. Testing both results together requires a simulation in which BHs with masses consistent with the observed relations inject energy alongside SNe in a statistical sample of halos. In this paper, we perform this test with the cosmological hydrodynamical simulation CROCODILE \citep{okuOsakaFeedbackModel2024b}, which is based on the Osaka feedback model \citep{shimizuOsakaFeedbackModel2019, okuOsakaFeedbackModel2022}. Its AGN feedback follows the stochastic thermal model of EAGLE \citep{boothCosmologicalSimulationsGrowth2009, schayeEAGLEProjectSimulating2015} with the angular-momentum-limited Bondi accretion of \citet{rosas-guevaraImpactAngularMomentum2015}. Its SN feedback adopts a metallicity- and redshift-dependent top-heavy initial mass function \citep{chonImpactCosmicBackground2022} and a metallicity-dependent hypernova fraction. Together, these raise the SN energy per unit stellar mass at the lowest metallicities by more than an order of magnitude above that at high metallicity \citep{okuOsakaFeedbackModel2024b}. In EAGLE and IllustrisTNG, by contrast, it exceeds its canonical value by at most a factor of three to four \citep{schayeEAGLEProjectSimulating2015, pillepichSimulatingGalaxyFormation2018}. This SN energy budget affects both steps, because stellar feedback regulates the onset of BH growth and provides the energy that AGN feedback must exceed. In the fiducial run of \citet{okuOsakaFeedbackModel2024b}, the median BH mass--stellar mass relation lies near the lower edge of the region spanned by the local observations. We therefore recalibrate $C_{\rm visc}$ in this paper, so that this relation becomes more concordant with the observed region (Section~\ref{sec:runs} and Appendix~\ref{ape:update}).

With this newly calibrated model, we follow the main progenitors of the central galaxies of 1751 halos with present-day FoF masses of $10^{11.5} \le M_{\rm Halo,0}/M_\odot \le 10^{14}$. Because the calibration uses only the BH mass--stellar mass relation, we first test whether the BHs grow with the central stellar surface density as found by \citet{byrneStellarFeedbackregulatedBlack2023}. We also determine the stellar mass, central stellar surface density, and halo mass at which the BHs begin to grow rapidly as a function of present-day halo mass. We then compare our fiducial run with a companion run without BHs. This comparison allows us to examine how BHs affect the cosmic star formation history and whether the onset mass scale is imprinted on the stellar content of halos. Next, we determine when the AGN energy injection rate exceeds that of SNe in halos of different masses. Finally, we test the criterion of \citet{chenQuenchingContestGalaxy2020} galaxy by galaxy. For each central galaxy, we compare the epoch at which it meets the criterion with the epoch at which it leaves the star-forming main sequence.

The remainder of this paper is organized as follows. Section~\ref{sec:method} describes the simulation and our analysis methods. Section~\ref{sec:results} presents the results, and Section~\ref{sec:discussion} discusses them. Section~\ref{sec:summary} summarizes our conclusions.

\section{Methods} \label{sec:method}

\subsection{The CROCODILE simulation} \label{sec:sim}

We use the cosmological hydrodynamical simulation CROCODILE \citep{okuOsakaFeedbackModel2024b}, run with the smoothed particle hydrodynamics code \textsc{gadget4-osaka} \citep{romanoDustDiffusionSPH2022, romanoCoevolutionMolecularHydrogen2022,okuOsakaFeedbackModel2024b}, based on the public code \textsc{gadget-4} \citep{springelSimulatingCosmicStructure2021}. 
CROCODILE incorporates subgrid physics, including radiative cooling, a uniform ultraviolet background \citep{haardtRadiativeTransferClumpy2012}, star formation, as well as stellar feedback and black hole physics.
We use the framework of the CROCODILE simulation with the modifications described in Section~\ref{sec:runs} and Appendix~\ref{ape:update}, and summarize below the parts that are relevant to this work.

The simulation box has a side length of $L_{\rm box} = 50\,h^{-1}\,{\rm cMpc}$ and contains $2 \times 512^3$ particles, giving a dark matter particle mass of $m_{\rm DM} = 6.74 \times 10^7\,h^{-1}\,M_\odot$ and a gas particle mass of $m_{\rm gas} = 1.26 \times 10^7\,h^{-1}\,M_\odot$. Each gas particle can spawn up to two star particles, so the star particle mass is $m_{\rm gas}/2$. The gravitational softening length is $3.38\,h^{-1}$ comoving kpc for all particle types, limited to a maximum of $0.5\,h^{-1}$ physical kpc; at $z \lesssim 5.8$ it is therefore $\epsilon = 0.74$ physical kpc.

The SN feedback model of CROCODILE combines a metallicity- and redshift-dependent initial mass function (IMF) with a two-component feedback scheme that consists of local mechanical feedback \citep{okuOsakaFeedbackModel2022} and hot galactic wind \citep{kimFrameworkMultiphaseGalactic2020}.
The IMF has a top-heavy component whose mass fraction depends on metallicity and redshift, based on simulations of star cluster formation by \citet{chonImpactCosmicBackground2022}, which increases the fraction of massive stars at low metallicity and high redshift. In addition, a fraction of the core-collapse SNe with progenitor masses of $20$--$40\,M_\odot$ explode as hypernovae \citep{kobayashiGalacticChemicalEvolution2006, nomotoNucleosynthesisStarsChemical2013}, with an explosion energy of $10^{52}$~erg. This fraction is 50 per cent at $Z < 10^{-3}$ and 1 per cent otherwise \citep{okuOsakaFeedbackModel2024b}. As a result, the SN energy per unit stellar mass formed, $\zeta_{\rm SN}(z, Z)$, increases from $\simeq (0.6$--$1.2) \times 10^{49}\,{\rm erg}\,M_\odot^{-1}$ at $Z \gtrsim 10^{-2}$ to $\simeq (2$--$3) \times 10^{50}\,{\rm erg}\,M_\odot^{-1}$ at $Z \lesssim 10^{-4}$, while its redshift dependence is within a factor of two at fixed $Z$ \citep[see][Figure~1]{okuOsakaFeedbackModel2024b}. This dependence hardly affects when AGN feedback becomes dominant (Section~\ref{sec:energy}), because the progenitor gas has $Z>0.1\,Z_\odot$ by then, and fixing $Z=Z_\odot$ leaves that epoch unchanged.

The BH growth and AGN feedback follow the models used in the EAGLE project \citep{schayeEAGLEProjectSimulating2015, crainEAGLESimulationsGalaxy2015}.
A BH particle is seeded in a halo when the total halo mass exceeds $10^{10} \, h^{-1} \, M_\odot$, the total stellar mass within the halo exceeds $10^{8} \, h^{-1} \, M_\odot$, and the halo does not contain a BH. Each BH particle has a particle mass $m_{\mathrm{part}}$, used for the gravitational calculation, and a subgrid BH mass $M_{\mathrm{BH}}$, used for gas accretion and feedback. A gas particle with the minimum gravitational potential in the halo is converted into a BH particle with an initial subgrid BH mass of $M_{\rm seed} = 10^{5}\,h^{-1}\,M_\odot$. If the BH lies within three times the gravitational softening length from the star particle with the minimum potential of its FoF halo, it is repositioned and assigned the bulk velocity of the halo, which mimics the dynamical friction that keeps BHs near the centers of galaxies. A lower $M_{\rm seed}$ delays the early BH growth, because the Bondi rate scales as $M_{\rm BH}^2$, but the BH masses converge at $M_\ast \gtrsim 10^{11}\,M_\odot$ \citep[][Figure~7]{okuOsakaFeedbackModel2024b}.

The accretion rate is the minimum of the Eddington rate and an angular-momentum-limited Bondi rate \citep{bondiMechanismAccretionStars1944, rosas-guevaraImpactAngularMomentum2015},
\begin{equation}
\dot{M}_{\mathrm{acc}} = \min\left( \dot{M}_{\mathrm{Edd}}, C \dot{M}_{\mathrm{Bondi}} \right),
\end{equation}
where
\begin{equation}
\dot{M}_{\mathrm{Bondi}} = \frac{4\pi G^2 M_{\mathrm{BH}}^2 \rho}{c_\mathrm{s}^3}, \label{eq:bondi}
\end{equation}
$G$ is the gravitational constant, and $\rho$ and $c_\mathrm{s}$ are the density and sound speed of the gas around the BH, respectively. The factor $C = \min\!\left( C_{\mathrm{visc}}^{-1} (c_\mathrm{s} / v_\phi)^3,\, 1 \right)$, where $v_\phi$ is the rotational velocity of the gas around the BH, and $C_{\mathrm{visc}}$ is a dimensionless parameter that accounts for the angular momentum of the gas and the unresolved viscous transport in the accretion disk. A lower value of $C_{\rm visc}$ corresponds to a higher subgrid viscosity and enhances the accretion onto the BH \citep{rosas-guevaraImpactAngularMomentum2015, crainEAGLESimulationsGalaxy2015}. 
Following \citet{rosas-guevaraImpactAngularMomentum2015}, this parameter can be expressed as $C_{\rm visc} = 2\pi [\alpha_{\rm visc}(H/R)^2]^{-1}$, where $\alpha_{\rm visc}$ is the dimensionless viscosity parameter and $H/R$ is the aspect ratio of the accretion disk. 
In this paper, we adopt $C_{\rm visc} = 100\pi$, corresponding to $\alpha_{\rm visc} = 0.1$ and $H/R \simeq 0.45$, which are plausible values for a geometrically thick accretion flow (e.g., \citealt{dhang3DGlobalSimulations2019}).
The original CROCODILE paper by \citet{okuOsakaFeedbackModel2024b} used $C_{\rm visc} = 200\pi$.
The subgrid BH mass grows at the rate $\dot{M}_{\mathrm{BH}} = (1 - \epsilon_\mathrm{r}) \dot{M}_{\mathrm{acc}}$, where $\epsilon_\mathrm{r}=0.1$ is the radiative efficiency. The particle mass of a BH particle increases with swallowing surrounding gas particles stochastically; each neighboring gas particle $j$ is accreted with probability $p_{j, \mathrm{acc}} = w_j \Delta m/\rho$, where $w_j$ is its SPH kernel weight and $\Delta m = \max(M_{\mathrm{BH}} - m_{\mathrm{part}}, 0)$.

AGN feedback is injected thermally and stochastically. The energy reservoir of each BH is charged at the rate
\begin{equation}
\dot{E}_{\mathrm{res}} = \epsilon_\mathrm{f}  \epsilon_\mathrm{r} \dot{M}_{\mathrm{acc}} c^2, 
\label{eq:agn-energy}
\end{equation}
where $\epsilon_\mathrm{f} = 0.15$ is the fraction of the radiated energy that couples thermally to the surrounding gas, calibrated to reproduce the present-day BH mass density and the normalization of the BH scaling   \citep{boothCosmologicalSimulationsGrowth2009}. 
Therefore, a fraction $\epsilon_{\rm r} \epsilon_{\rm f} = 0.015$ of the accreted rest-mass energy is returned to the gas. 
When the reservoir energy $E_{\mathrm{res}}$ suffices to heat at least one neighboring gas particle by $\Delta T_{\mathrm{AGN}}= 10^{8.5}\,\mathrm{K}$, each neighbor $j$ is heated with probability
\begin{equation}
p_{j,\mathrm{FB}} = \frac{(\gamma - 1)\mu_{\rm i} m_{\rm p} w_j E_{\mathrm{res}}}{\rho\, k_{\rm B} \Delta T_{\mathrm{AGN}}},
\end{equation}
where $\gamma$ is the adiabatic index, $\mu_{\rm i}$ is the mean molecular weight of primordial ionized gas, $m_{\rm p}$ is the proton mass, and $k_{\rm B}$ is the Boltzmann constant. A heated particle receives the energy $E_{j,\mathrm{FB}} = m_j k_{\rm B} \Delta T_{\mathrm{AGN}}/[(\gamma - 1) \mu_{\rm i} m_{\rm p}]$, which is subtracted from the reservoir.

\subsection{Runs and calibration of BH growth} \label{sec:runs}

We analyze two runs performed with our updated \textsc{gadget4-osaka} code from the same initial conditions: the Fiducial run, which includes BHs and AGN feedback as described above, and the NoBH run, which is identical except that no BHs are seeded. For comparison, we also show the fiducial run of \citet{okuOsakaFeedbackModel2024b}, performed with their code, which we refer to as the ON24 run.
Our code and the Fiducial model parameters are the same as the ON24 code and its parameters, except for the value of $C_{\rm visc}$, the evaluation method of the sound speed entering the Bondi accretion rate, and some minor code updates, as described below and in Appendix~\ref{ape:update}.
The lower $C_{\rm visc}$ in this paper enhances BH accretion and brings the median relation between BH mass and galaxy stellar mass at $z \simeq 0.1$ into better agreement with the local observations compiled by \citet{habouzitSupermassiveBlackHoles2021}, as demonstrated in Section~\ref{sec:global}. 

In the ON24 code, the sound speed $c_{\rm s}$ entering Equation~\eqref{eq:bondi} was always computed from the temperature of the effective equation of state imposed on star-forming gas in the EAGLE simulation, which underestimates the sound speed when applied to diffuse gas. Instead, the current code uses the larger of this value and the actual sound speed of the surrounding gas. 
A test run with the updated sound speed and $C_{\rm visc} = 200\pi$ gives a median BH mass--stellar mass relation at $z \simeq 0.1$ that differs from that of the ON24 run by only 0.05~dex on average (Appendix~\ref{ape:update}).

\subsection{Halo sample and progenitor tracking} \label{sec:sample_selection}

Halos are identified with the FoF algorithm \citep{davisEvolutionLargescaleStructure1985}, and their substructures with \textsc{subfind} \citep{springelPopulatingClusterGalaxies2001a,dolagSubstructuresHydrodynamicalCluster2009}. We select halos by their FoF mass at $z = 0$, hereafter denoted by $M_{\rm Halo,0}$. Of the 167,853 FoF groups at $z = 0$, the 1751 halos with $10^{11.5} \le M_{\rm Halo,0}/M_\odot \le 10^{14}$ form our sample. 
We divide the sample into four bins: $10^{11.5}$--$10^{12.0}\,M_\odot$ ($N = 1115$), $10^{12.0}$--$10^{12.5}\,M_\odot$ ($N = 394$), $10^{12.5}$--$10^{13.0}\,M_\odot$ ($N = 151$), and $10^{13.0}$--$10^{14.0}\,M_\odot$ ($N = 91$).

For each halo, we define the central galaxy as the most massive subhalo of the FoF group at $z = 0$ and follow its main progenitor back in time with the \textsc{subfind} merger tree, which links consecutive snapshots \citep{springelSimulationsFormationEvolution2005a}; the 17 snapshots we use span $z \simeq 9.9$ to $z = 0$. Unless otherwise stated, all redshift-dependent quantities shown for a halo mass bin are medians over the main progenitors of the $z = 0$ halos in that bin, so that the bins are defined by the present-day halo mass. 

All BH-related quantities refer to the central BH, identified at $z = 0$ as the BH particle closest to the center of the central galaxy. We trace this BH back in time using its particle ID. Progenitors that do not yet contain this BH are excluded when calculating the medians of BH-related quantities. We define the stellar mass of a galaxy, $M_\ast$, as the total stellar mass enclosed within twice its stellar half-mass radius, except for the stellar-to-halo mass relation (Section~\ref{sec:global-sf}), where we use the stellar mass within 30 physical kpc. For the main progenitors, we also use $M_{200\mathrm{c}}$, the mass within the radius enclosing a mean density of 200 times the critical density, and the virial mass $M_{\rm vir}$ defined with the overdensity of \citet{bryanStatisticalPropertiesXRay1998}; we use $M_{\rm vir}$ and the corresponding radius $R_{\rm vir}$ to compute the binding energy.

To compare the Fiducial and NoBH runs halo by halo, we construct merger trees for both runs and match the halos at the earliest progenitor level of each tree, i.e., the oldest halos without further progenitors, by their spatial positions. Because both runs start from the same initial conditions, the matched halos share a common origin and can be followed forward in time consistently; we verified the matches by their small initial separations and consistent descendant trajectories. Counterparts are identified for 1060, 385, 148, and 88 of the 1115, 394, 151, and 91 halos in the four halo mass bins.


\section{Results} \label{sec:results}

\subsection{The calibrated BH population} \label{sec:global}

\begin{figure*}[tp]
    \includegraphics[width=\linewidth]{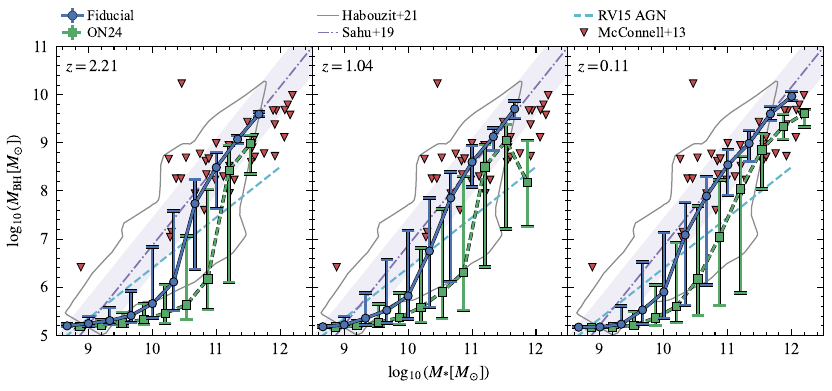}
    \caption{Relation between BH mass and stellar mass (within twice the stellar half-mass radius) of galaxies at $z \simeq 2.21$, $1.04$, and $0.11$ (from left to right).
    The points and error bars show the median and the 16th and 84th percentiles of the mass of the most massive BH in each galaxy, in bins of stellar mass.
    The solid blue line (Fiducial) shows the run analyzed in this paper (our code with $C_\mathrm{visc} = 100\pi$), and the dashed green line shows the ON24 run ($C_\mathrm{visc} = 200\pi$; \citealt{okuOsakaFeedbackModel2024b}).
    The gray contour encloses the region occupied by most of the local observational samples compiled by \citet{habouzitSupermassiveBlackHoles2021}, and the red inverted triangles show the measurements of \citet{mcconnellRevisitingScalingRelations2013}.
    The purple dash-dotted line and shaded band show the $M_{\rm BH}$--$M_{\ast,\rm gal}$ relation of \citet{sahuBlackHoleMass2019} for their full sample of 76 early-type galaxies and its rms scatter of 0.58~dex.
    The light blue dashed line shows the relation between BH mass and total stellar mass of local broad-line AGN derived by \citet{reinesRelationsCentralBlack2015}, $\log_{10}(M_{\rm BH}/M_\odot) = 7.45 + 1.05\log_{10}(M_\ast/10^{11}\,M_\odot)$.}
    \label{fig:BH-stellar}
\end{figure*}

Figure~\ref{fig:BH-stellar} compares the BH mass--stellar mass relation in the Fiducial and ON24 runs. At $z \simeq 0.11$, the median BH mass of the ON24 run lies near the lower boundary of the range spanned by local observations, as noted by \citet{okuOsakaFeedbackModel2024b}. It falls 0.1--0.2~dex below this range at $M_\ast \simeq 10^{9.7}$--$10^{10}\,M_\odot$ and at $10^{11.7}\,M_\odot$.
In contrast, the median of the Fiducial run lies within the observational range across the entire stellar mass range and approaches the relations of early-type galaxies reported by \citet{mcconnellRevisitingScalingRelations2013} and \citet{sahuBlackHoleMass2019} at the high-mass end. 

Compared to the ON24 run, the Fiducial run predicts that BHs begin to grow rapidly at lower stellar masses and reach higher masses at fixed $M_\ast$ at all three redshifts shown. 
The reduced $\chi^2$ of the median relation relative to the observations of \citet{mcconnellRevisitingScalingRelations2013} decreases from 15.64 in the ON24 run to 8.19 in the Fiducial run, indicating improved agreement with observations. This improvement results from the enhanced mass accretion rates associated with a lower value of $C_{\rm visc} = 100\pi$, as described in Section~\ref{sec:runs}. 
Using this calibrated model, we next investigate the physical conditions that govern the onset of rapid BH growth and the subsequent impact of AGN feedback on star formation.

Since the impact of AGN feedback is expected to depend on host halo mass, we examine the evolution of galaxies in four halo mass bins, defined by their present-day halo mass. %
These bins span $M_{\rm Halo,0}/M_\odot = 10^{11.5}-10^{14}$ at $z = 0$,
and the lowest mass bin, $M_{\rm Halo,0}/M_\odot = 10^{11.5}-10^{12}$, corresponds to the halo mass scale at which AGN feedback begins to affect the stellar content of galaxies.

\subsection{Two-stage BH growth and its onset} \label{sec:onset}

We first investigate the conditions for rapid BH growth by following \citet{byrneStellarFeedbackregulatedBlack2023}, who used FIRE zoom-in simulations.
They demonstrated that central BHs can grow rapidly once the stellar surface density within the central kiloparsec, $\Sigma^\ast_{\rm 1kpc}$, exceeds a critical value of $\Sigma_{\rm crit} \sim 10^{9.5}~{\rm M}_\odot{\rm kpc^{-2}}$. 
They attributed this transition to the deepening of the central gravitational potential, which allows gas to be retained against stellar feedback and efficiently accreted onto the central BH.
They also found that the stellar mass within $0.1\,R_{\rm vir}$ and the virial halo mass cross $M_{\ast} \simeq 4 \times 10^{10}~{\rm M_\odot}$ and $M_{\rm vir} \simeq 1.1 \times 10^{12}~{\rm M_\odot}$, respectively, around the onset of rapid BH growth.
Unlike $\Sigma_{\rm crit}$, which appears as a sharp kink in the relation between BH mass and $\Sigma^\ast_{\rm 1kpc}$, these mass thresholds were obtained by optimizing the timing of the threshold crossings, because no specific values were expected a priori.
Note that we measure $M_\ast$ within twice the stellar half-mass radius (Section~\ref{sec:sample_selection}), so that our stellar masses are defined differently from theirs.
Notably, the simulations of \citet{byrneStellarFeedbackregulatedBlack2023} did not include AGN feedback, leaving its impact on the onset of rapid BH growth unclear.
We therefore investigate whether their findings also hold in our CROCODILE simulation, which includes thermal AGN feedback.

\begin{figure*}[tp]
    \centering
    \includegraphics[width=0.98\textwidth]{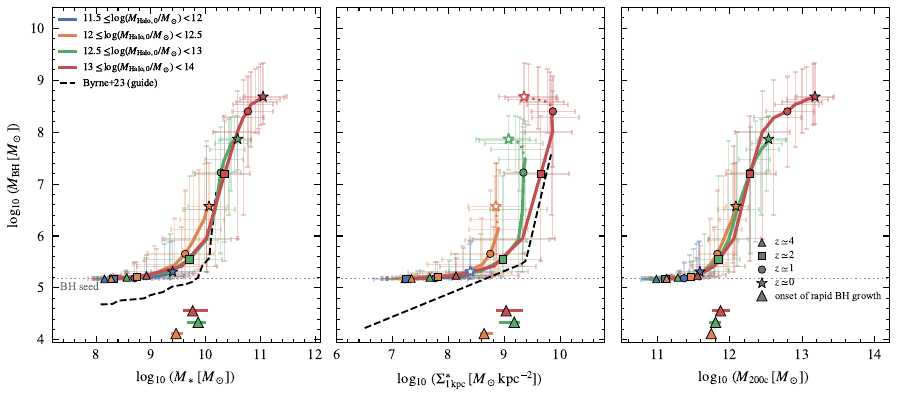}
    \caption{Median evolutionary tracks of the main progenitors in the planes of BH mass versus stellar mass (left), stellar surface density within 1~kpc (middle), and halo mass $M_{200\mathrm{c}}$ (right), for the present-day FoF halo mass bins of $10^{11.5}$--$10^{12.0}$ (blue), $10^{12.0}$--$10^{12.5}$ (orange), $10^{12.5}$--$10^{13.0}$ (green), and $10^{13.0}$--$10^{14.0}\,M_\odot$ (red). The BH mass is that of the central BH, and all quantities are medians over the progenitors that host it; the error bars show the 16th--84th percentile ranges. Symbols along each track mark $z \simeq 4$ (triangles), $2$ (squares), $1$ (circles), and $0$ (stars). The horizontal dotted line indicates the seed mass. In the middle panel, the tracks turn back once $\Sigma_\ast^{1\,\mathrm{kpc}}$ reaches its maximum; the returning segments (dotted lines, open symbols) are excluded from the fits. Filled triangles along the bottom axis mark the onset of rapid BH growth from the sigmoid fit of Equation~\eqref{eq:sigmoid}, with horizontal bars spanning the 95 per cent bootstrap intervals; they are offset vertically for clarity. The $10^{11.5}$--$10^{12.0}\,M_\odot$ bin does not reach the onset and has no triangle. The black dashed lines in the left and middle panels show guideline relations based on \citet{byrneStellarFeedbackregulatedBlack2023}: the relation of their Milky Way-mass galaxies (left) and a track traced by eye from their results (middle).}
    \label{fig:bh-growth}
\end{figure*}

Figure~\ref{fig:bh-growth} shows the median evolutionary tracks of $M_{\rm BH}$ as a function of $M_\ast$ (left), $\Sigma^\ast_{\rm 1kpc}$ (middle), and $M_{\rm 200c}$ (right) for the four halo mass bins, $M_{\rm Halo,0}/M_\odot = 10^{11.5}$--$10^{12.0}$, $10^{12.0}$--$10^{12.5}$, $10^{12.5}$--$10^{13.0}$, and $10^{13.0}$--$10^{14.0}$.
BHs in halos with present-day masses of $> 10^{12}~{\rm M}_\odot$ exhibit two distinct growth phases: an initial slow-growth phase, during which their masses remain close to the initial seed mass, followed by a rapid-growth phase, during which their masses increase by 1.4--3.5~dex by $z = 0$.
The transition between these two phases occurs when $M_\ast$, $\Sigma^\ast_{\rm 1kpc}$, and $M_{\rm 200c}$ reach characteristic values, as discussed in more detail below.
For comparison, we also show the reference relations presented by \citet{byrneStellarFeedbackregulatedBlack2023} as black dashed curves in the left and middle panels.
The overall BH growth behavior in our simulation, which includes AGN feedback, is broadly consistent with that in \citet{byrneStellarFeedbackregulatedBlack2023}, which did not include AGN feedback, although the transition occurs at slightly lower values of $M_\ast$ and $\Sigma^\ast_{\rm 1kpc}$ in our model.
This agreement suggests that AGN feedback itself may have only a minor impact on the onset of rapid BH growth.

Next, to quantitatively characterize the transition from slow to rapid BH growth, we fit the median evolutionary track for each halo mass bin 
in Figure~\ref{fig:bh-growth}
with a sigmoid function,
\begin{equation}
    y = y_0 + \frac{A}{1 + \exp[-(x - x_0)/w]},
    \label{eq:sigmoid}
\end{equation}
where $y = \log_{10} M_{\rm BH}$, and $x$ represnts $\log_{10} M_\ast$, $\log_{10}\Sigma_\ast^{1\,\mathrm{kpc}}$, or $\log_{10} M_{200\mathrm{c}}$. 
The parameters $y_0$, $A$, $x_0$, and $w$ characterize the seed BH mass, the total increase in BH mass, the transition midpoint, and the characteristic transition width, respectively.
We determine all four parameters by unweighted least-squares fitting, with a survey range of $3 \le y_0 \le 7$, $\delta + 0.01 \le A \le 8$, $0.02 \le w \le 2$. 
We define the onset of rapid BH growth as the point at which the fitted curve rises by $\delta = 0.3$~dex above the seed level, $x_{\rm on} = x_0 - w\ln(A/\delta - 1)$.
We confirmed that the fitting results do not significantly change when the value of $\delta$ is varied within the range from 0.2 to 0.5.
For the fits in $\Sigma_\ast^{1\,\mathrm{kpc}}$, we use only the rising branch of each evolutionary track, up to its maximum.

Our sigmoid fits successfully reproduce all the median evolutionary tracks with rms residuals of 0.01--0.14~dex.
From these fits, we determine the characteristic values of $M_\ast$, $\Sigma_\ast^{1\,\mathrm{kpc}}$, and $M_{200\mathrm{c}}$, at the onset of rapid BH growth and estimate the corresponding redshifts by interpolating along the median evolutionary tracks linearly in $\log(1+z)$.
Table~\ref{tab:onset} lists those characteristic values and the corresponding redshifts obtained for the three halo mass bins with $M_{\rm Halo,0} \geq 10^{12}~{\rm M_\odot}$.

\begin{deluxetable*}{lcccccc}
\tablecaption{Onset of rapid BH growth from the sigmoid fits to the median tracks (Figure~\ref{fig:bh-growth}). \label{tab:onset}}
\tablehead{
\colhead{$M_{\rm Halo,0}$ bin} & \colhead{$\log_{10}(M_\ast/M_\odot)$} & \colhead{$z$} & \colhead{$\log_{10}(\Sigma_\ast^{1\,\mathrm{kpc}}/M_\odot\,\mathrm{kpc}^{-2})$} & \colhead{$z$} & \colhead{$\log_{10}(M_{200\mathrm{c}}/M_\odot)$} & \colhead{$z$}
}
\startdata
$10^{12.0}$--$10^{12.5}\,M_\odot$ & $9.46^{+0.14}_{-0.09}$ & $1.33^{+0.07}_{-0.13}$ & $8.64^{+0.15}_{-0.07}$ & $1.28^{+0.10}_{-0.19}$ & $11.74^{+0.03}_{-0.03}$ & $1.32^{+0.09}_{-0.12}$ \\
$10^{12.5}$--$10^{13.0}\,M_\odot$ & $9.86^{+0.14}_{-0.20}$ & $1.97^{+0.32}_{-0.13}$ & $9.18^{+0.11}_{-0.27}$ & $1.88^{+0.47}_{-0.09}$ & $11.80^{+0.08}_{-0.08}$ & $2.32^{+0.26}_{-0.20}$ \\
$10^{13.0}$--$10^{14.0}\,M_\odot$ & $9.76^{+0.27}_{-0.18}$ & $3.08^{+0.21}_{-0.26}$ & $9.03^{+0.31}_{-0.18}$ & $3.09^{+0.21}_{-0.32}$ & $11.87^{+0.13}_{-0.11}$ & $3.17^{+0.30}_{-0.36}$ \\
\enddata
\tablecomments{The onset of rapid BH growth is the point at which the fitted sigmoid has risen by 0.3~dex above the seed level; the superscripts and subscripts give the 95 per cent bootstrap intervals. The $10^{11.5}$--$10^{12.0}\,M_\odot$ bin does not reach the onset by $z = 0$.}
\end{deluxetable*}

We find that these characteristic values are within the following ranges:
$\log_{10}(M_\ast/M_\odot) \simeq 9.5$--$9.9$,
$\log_{10}(\Sigma_\ast^{1,\mathrm{kpc}}/M_\odot\,\mathrm{kpc}^{-2}) \simeq 8.6$--$9.2$, and $\log_{10}(M_{200\mathrm{c}}/M_\odot) \simeq 11.7$--$11.9$.
Our key finding is that these characteristic values are remarkably similar across the three halo mass bins, despite their present-day halo masses spanning two orders of magnitude.
This suggests that the onset of rapid BH growth is governed by physical conditions that depend only weakly on the assembly histories of their host halos.
Combined with the earlier assembly of more massive halos, these nearly universal conditions imply that halos with higher present-day masses undergo the transition at higher redshifts.
Specifically, the transition occurs at $z \sim 1.3$, $z \sim 2.0$, and $z \sim 3.1$ for the three halo mass bins in order of increasing present-day mass.
For halos in the $10^{11.5}$--$10^{12.0}\,M_\odot$ bin, the median BH mass remains within $\simeq 0.15$~dex of the seed mass down to $z = 0$.
This is consistent with the fact that these lower-mass halos have not yet reached any of the three characteristic thresholds for the onset of rapid BH growth.

We note that the spatial resolution of our simulation ($\epsilon = 0.74$~physical kpc) may be insufficient to reliably measure the stellar surface density within the central 1~kpc.
To assess the impact of this limitation, we repeat the above analysis using the stellar surface density measured within 3~kpc instead.
The characteristic values of $\Sigma_\ast^{3\,\mathrm{kpc}}$ are $\simeq 0.5$--$0.8$~dex lower than those of $\Sigma_\ast^{1\,\mathrm{kpc}}$, as the larger aperture includes lower-density outer regions.
Nevertheless, the inferred transition redshifts change only by $\Delta z \lesssim 0.2$.
These results suggest that the aperture choice has only a minor impact on our conclusions regarding the onset of rapid BH growth.

\subsection{Impact of the BHs on the cosmic star formation history and the stellar content of halos} \label{sec:global-sf}

\begin{figure}[tp]
    \centering
    \includegraphics[width=\linewidth]{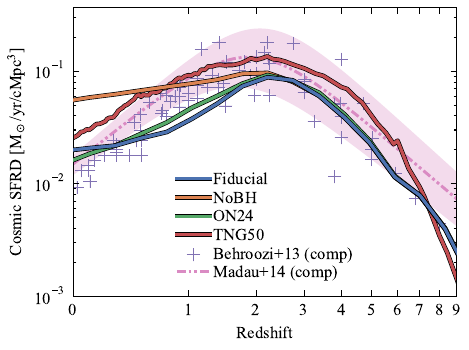}
    \caption{Redshift evolution of the cosmic star formation rate density (SFRD).
    The blue, orange, and green lines show the Fiducial, NoBH, and ON24 runs, respectively.
    The red line shows the TNG50 simulation \citep{nelsonFirstResultsTNG502019}, and the purple plus signs show the compilation of \citet{behrooziAverageStarFormation2013}.
    The pink dot-dashed line and shaded region show the fitting function of \citet{madauCosmicStarFormation2014} and its uncertainty.}
    \label{fig:sfrd}
\end{figure}

We now turn to the impact of rapidly growing BHs on the evolution of their host galaxies.
Figure~\ref{fig:sfrd} shows the redshift evolution of the cosmic star formation rate density (SFRD) predicted by our simulations, together with observational estimates \citep{behrooziAverageStarFormation2013, madauCosmicStarFormation2014}.
The cosmic SFRD in our Fiducial run is broadly consistent with the observationally inferred evolution, although it is lower by a factor of $\simeq 2$ at $0.5 \lesssim z \lesssim 2$.

To assess the impact of AGN feedback, we compare the Fiducial and NoBH runs.
The cosmic SFRD in the NoBH run begins to exceed that in the Fiducial run at $z \sim 2.2$, with the difference increasing to a factor of $\sim 3$ by $z \sim 0$.
These results indicate that AGN feedback plays an important role in suppressing star formation in galaxies after cosmic noon, thereby limiting their subsequent stellar mass growth.
A similarly delayed but more significant impact of AGN feedback was also reported in the IllustrisTNG simulations, which performed a comparable experiment with and without BHs \citep{pillepichSimulatingGalaxyFormation2018}.
However, IllustrisTNG predicts a noticeable suppression of the cosmic SFRD already at $z \sim 4$, approximately 2~Gyr earlier than in our simulations.
This difference may reflect variations in the implementations of SN and AGN feedback between the two simulation suites.

\begin{figure}[tp]
    \centering
    \includegraphics[width=\linewidth]{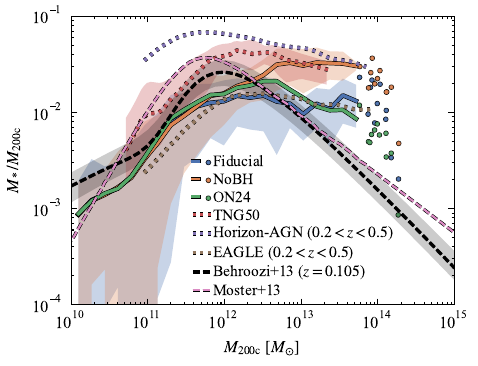}
    \caption{Stellar-to-halo mass ratio (SHMR) at $z = 0$ as a function of halo mass. For CROCODILE, the halo mass is $M_{200\mathrm{c}}$ and the stellar mass is that of the central galaxy within 30 physical kpc.
    The blue and orange lines show the mean SHMR of the Fiducial and NoBH runs in bins of halo mass, with the shaded regions indicating the scatter in each bin, and the green line shows the ON24 run.
    For $M_{200\mathrm{c}} > 10^{13.7}\,M_\odot$, where the number of halos is small, individual halos are shown as points.
    The red dotted line shows TNG50, and the purple and brown dotted lines show Horizon-AGN and EAGLE at $0.2 < z < 0.5$ from the compilation of \citet{shuntovCOSMOS2020CosmicEvolution2022}.
    The black and pink dashed lines show the abundance-matching relations of \citet{behrooziAverageStarFormation2013} and \citet{mosterGalacticStarFormation2013}, respectively.}
    \label{fig:shmr}
\end{figure}

Next, we show the stellar-to-halo mass ratio (SHMR) at $z = 0$ in Figure~\ref{fig:shmr}.
The Fiducial and NoBH runs yield similar SHMRs at $M_{200\mathrm{c}} \lesssim 10^{11.7}\,M_\odot$.
Above this mass, however, the SHMR in the Fiducial run becomes increasingly lower than that in the NoBH run, reaching a factor of $\simeq 3$ difference at $M_{200\mathrm{c}} \simeq 10^{13}\,M_\odot$.
Notably, the halo mass at which the two runs begin to diverge closely matches the characteristic halo mass for the onset of rapid BH growth listed in Table~\ref{tab:onset}.
This suggests that AGN feedback becomes increasingly effective at suppressing star formation once central BHs enter their rapid accretion-driven growth phase.

Figure~\ref{fig:shmr} also includes predictions from several cosmological simulations \citep[compiled by][]{shuntovCOSMOS2020CosmicEvolution2022} and observational estimates based on abundance matching \citep{behrooziAverageStarFormation2013, mosterGalacticStarFormation2013}.
The EAGLE simulation, which employs an AGN feedback prescription similar to that adopted in our simulations, predicts an SHMR in good agreement with our Fiducial run.
In contrast, TNG50 and Horizon-AGN predict systematically higher SHMRs across the entire halo mass range considered here, suggesting that their feedback implementations may be less effective at suppressing stellar mass growth than ours.

It is worth noting that observational estimates indicate that the SHMR peaks at $M_{200\mathrm{c}} \sim 10^{11.5}$--$10^{12}\,M_\odot$.
The steep decline in the SHMR toward higher halo masses suggests that strong AGN feedback plays an important role in suppressing star formation in massive galaxies.
However, none of the simulations shown in Figure~\ref{fig:shmr}, including ours, fully reproduce this observed trend, suggesting that there is still room for improvement in the modeling of AGN feedback.
Resolving this discrepancy is beyond the scope of the present study and is left for future work, e.g., by examining the impact of AGN jet feedback \citep[e.g.,][]{scharreEffectsStellarAGN2024b,szpilaNatureEvolutionEarly2025,graysonIntroducingRAFIKIRefining2026,liaoCrossCorrelatingLyman$a$Absorption2026}.

\subsection{BH accretion and star formation histories} \label{sec:sfr-bhar}

\begin{figure}[tp]
    \centering
    \includegraphics[width=\linewidth]{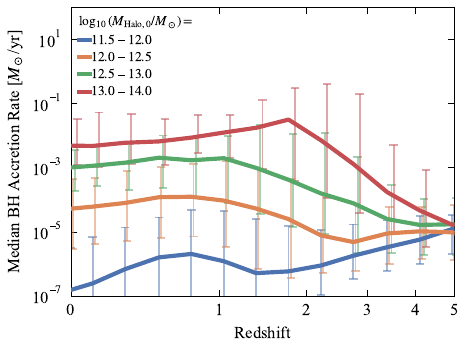}
    \caption{Redshift evolution of the median accretion rate of the central BHs for the halo mass bins $10^{11.5}$--$10^{12.0}$ (blue), $10^{12.0}$--$10^{12.5}$ (orange), $10^{12.5}$--$10^{13.0}$ (green), and $10^{13.0}$--$10^{14.0}\,M_\odot$ (red). The medians are taken over the progenitors that host the central BH, and the error bars show the 16th--84th percentile ranges.}
    \label{fig:bh-acc}
\end{figure}

\begin{figure}[tp]
    \centering
    \includegraphics[width=\linewidth]{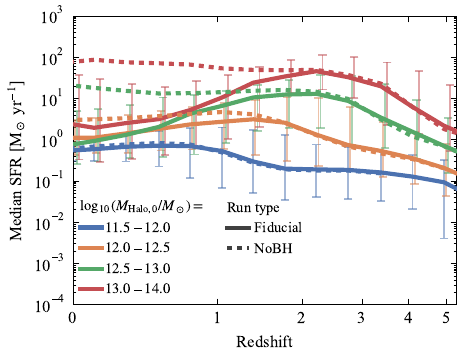}
    \caption{
        Redshift evolution of the median SFR of the central galaxies in the four halo mass bins (colors as in Figure~\ref{fig:bh-acc}).
        Solid lines show the median SFR of all main progenitors in the Fiducial run, with error bars spanning the 16th--84th percentile range.
        Dotted lines show the median SFR of the counterparts of the same halos in the NoBH run (Section~\ref{sec:sample_selection}).
        }
    \label{fig:sfr}
\end{figure}

To investigate how BH growth is linked to the regulation of star formation, we first compare the redshift evolution of BH accretion rates and SFRs across different halo mass bins.

Figure~\ref{fig:bh-acc} shows the redshift evolution of gas accretion rates onto central BHs for the four halo mass bins.
We compute, at each redshift, the median accretion rate of all central BHs in each mass bin (i.e., the BHs hosted by the main progenitors of the $z = 0$ halos in that bin), with error bars indicating the 16th--84th percentile ranges.

For the lowest halo mass bin, the accretion rate gradually declines toward lower redshifts.
Due to the persistently low accretion rates, BHs in these halos remain close to their seed masses throughout cosmic time, as shown in Figure~\ref{fig:bh-growth}.
In contrast, the three halo mass bins with present-day masses of $M_{\rm Halo,0} \geq 10^{12}\,M_\odot$ exhibit sharp increases in their accretion rates at certain redshifts, broadly coinciding with the onset of rapid BH growth listed in Table~\ref{tab:onset}.
The more massive halo bins reach higher peak accretion rates at earlier redshifts.
Following these peaks, the accretion rate gradually declines in the most massive bin, whereas the two intermediate-mass bins maintain nearly constant accretion rates.

Figure~\ref{fig:sfr} shows the redshift evolution of the median SFRs of central galaxies in each halo mass bin, comparing the Fiducial and NoBH runs.
In the Fiducial run, the SFR peaks at earlier redshifts and subsequently declines more steeply in more massive halos.
The SFRs in the NoBH run closely follow those in the Fiducial run until the latter reach their peak values.
Thereafter, however, the SFRs in the NoBH run remain relatively constant, in contrast to the pronounced declines seen in the Fiducial run.
This suggests that AGN feedback primarily regulates the decline of star formation after the SFR peak, rather than the initial rise toward the peak.

Notably, BH accretion and star formation exhibit different evolutionary trends.
In the two most massive halo mass bins, the median SFR begins to decline at $z \simeq 2$, whereas the median BH accretion rate continues to increase until $z \simeq 1.8$ in the $10^{13.0}$--$10^{14.0}\,M_\odot$ bin and until $z \simeq 0.5$--$1$ in the $10^{12.5}$--$10^{13.0}\,M_\odot$ bin.
Consequently, the energy injection rate from AGN feedback increases relative to that from SN feedback during this period, as discussed below.

\subsection{Transition from SN- to AGN-dominated feedback} \label{sec:energy}

In this section, we investigate when and in which dark matter halos AGN feedback becomes energetically dominant over SN feedback by comparing their energy injection rates across redshift and halo mass.
The AGN energy injection rate, $\dot{E}_{\rm AGN}$, is given by Eq.~(\ref{eq:agn-energy}) and is proportional to the gas accretion rate onto the central BH.
We estimate the SN energy injection rate as
\begin{equation}
    \dot{E}_{\mathrm{SN}} = \zeta_{\mathrm{SN}}(z,Z) \, \dot{M}_{\ast},
    \label{eq:esn}
\end{equation}
where $\dot{M}_{\ast}$ is the instantaneous star formation rate (SFR) of the galaxy, and $\zeta_{\mathrm{SN}}$ represents the SN energy injected per unit stellar mass formed.
We evaluate $\zeta_{\mathrm{SN}}$ as a function of redshift and the SFR-weighted gas metallicity of the galaxy.

\begin{figure}[tp]
    \centering
    \includegraphics[width=\linewidth]{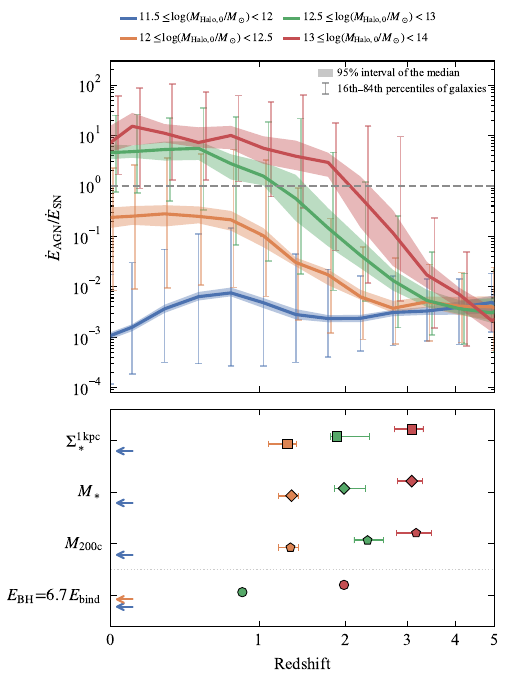}
    \caption{
        \emph{Top:} Redshift evolution of the ratio of the AGN to SN energy injection rates, $\dot{E}_\mathrm{AGN}/\dot{E}_\mathrm{SN}$, for the four halo mass bins (the same colors as in Figure~\ref{fig:bh-acc}). Lines show the median over the central galaxies that host the tracked central BH and have a non-zero SFR, shaded bands the 95 per cent bootstrap interval of the median, and error bars the 16th--84th percentile range of the individual ratios. The horizontal dashed line marks equal AGN and SN energy injection rates. \emph{Bottom:} Epochs of the onset of rapid BH growth from the median tracks of $\Sigma_\ast^{1\,\mathrm{kpc}}$ (squares), $M_\ast$ (diamonds), and $M_{200\mathrm{c}}$ (pentagons) (Table~\ref{tab:onset}), with horizontal bars showing the 95 per cent bootstrap intervals, and the epoch at which the median BH energy reaches 6.7 times the binding energy of the median halo, the threshold of \citet{chenQuenchingContestGalaxy2020} converted to our convention (circles; Section~\ref{sec:ebind}). Leftward arrows indicate bins that do not reach the corresponding epoch by $z = 0$.
    }
    \label{fig:agn-vs-sn-feedback}
\end{figure}

The upper panel of Figure~\ref{fig:agn-vs-sn-feedback} shows the redshift evolution of the median of the ratio $\dot{E}_{\rm AGN}/\dot{E}_{\rm SN}$ in each bin of present-day halo mass.
For comparison, the lower panel shows the redshifts at which rapid BH growth begins, as determined in Section~\ref{sec:onset}, and those at which the cumulative energy injected by AGN feedback reaches a characteristic threshold for quenching star formation, as discussed in the following section.
At high redshifts ($z \gtrsim 4$), the ratio remains below $\dot{E}_{\rm AGN}/\dot{E}_{\rm SN} \lesssim 10^{-2}$ in all halo mass bins, indicating that AGN feedback is energetically negligible compared to SN feedback.
At later epochs, the three halo mass bins with $\geq 10^{12}\,M_\odot$ exhibit gradual increases in $\dot{E}_{\rm AGN}/\dot{E}_{\rm SN}$.
This increase begins at higher redshifts in more massive halos, reflecting the earlier onset of rapid BH growth in their progenitors.
In contrast, in the lowest halo mass bin ($10^{11.5}$--$10^{12}\,M_\odot$), $\dot{E}_{\rm AGN}/\dot{E}_{\rm SN}$ remains nearly constant or declines slightly, consistent with the absence of rapid BH growth in these halos.

In the first and second most massive halo mass bins, $\dot{E}_{\rm AGN}/\dot{E}_{\rm SN}$ exceeds unity at $z \simeq 2.1$ and $z \simeq 1.2$, respectively, and eventually reaches values of $\gtrsim 5$.
This indicates that AGN feedback becomes energetically dominant over SN feedback in these massive galaxies, coinciding with a substantial suppression of star formation by more than an order of magnitude relative to the NoBH run, as shown in Figure~\ref{fig:sfr}.
In contrast, the $10^{12.0}$--$10^{12.5}\,M_\odot$ bin does not enter such an AGN-dominated phase.
The ratio saturates at $\dot{E}_{\rm AGN}/\dot{E}_{\rm SN} \sim 0.3$,
indicating that SN feedback remains energetically dominant over AGN feedback down to $z = 0$ in these less massive galaxies.
Nevertheless, AGN feedback still has a non-negligible impact on star formation even in this halo mass range.
As shown in Figure~\ref{fig:sfr}, the SFRs in this halo mass bin are suppressed by approximately a factor of three compared with those in the NoBH run.

\begin{figure}[tp]
    \centering
    \includegraphics[width=\linewidth]{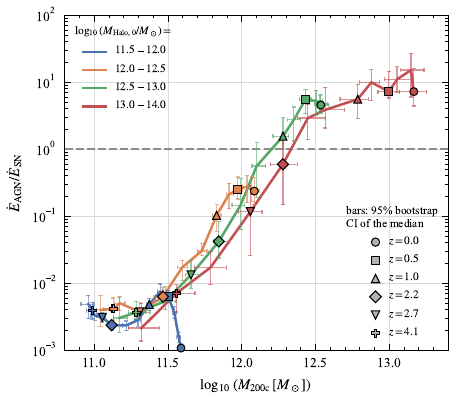}
    \caption{Ratio of the AGN to SN energy injection rates, $\dot{E}_\mathrm{AGN}/\dot{E}_\mathrm{SN}$, as a function of the halo mass $M_{200\mathrm{c}}$ of the median progenitor, for the four halo mass bins (the same colors as in Figure~\ref{fig:bh-acc}). Error bars show the 95 per cent bootstrap intervals of both medians (1000 resamplings of the halos). Markers indicate the snapshots at $z = 0$, $0.5$, $1.0$, $2.2$, $2.7$, and $4.1$.}
    \label{fig:ratio-vs-m200c}
\end{figure}

Next, we investigate the conditions under which galaxies enter an AGN-dominated phase, defined by $\dot{E}_{\rm AGN}/\dot{E}_{\rm SN} \geq 1$.
Figure~\ref{fig:ratio-vs-m200c} shows the median ratio $\dot{E}_{\rm AGN}/\dot{E}_{\rm SN}$ as a function of progenitor halo mass at each redshift, $M_{200\rm c}$,
for each sample of present-day halo mass.
We find a strong positive correlation between $M_{200\rm c}$ and $\dot{E}_{\rm AGN}/\dot{E}_{\rm SN}$, with little dependence on present-day halo mass, except for the lowest halo mass bin.
In both of the two most massive halo mass bins, $\dot{E}_{\rm AGN}/\dot{E}_{\rm SN}$ exceeds unity at $\log_{10}(M_{200\rm c}/M_\odot)\sim 12.3$ with a difference of only $\sim 0.2$ dex between the two mass-bin samples, at $z\lesssim 1-2$. 
Thus, AGN feedback becomes energetically dominant at a nearly universal halo mass, similar to the onset of rapid BH growth, which occurs at $\log_{10}(M_{200\rm c}/M_\odot)\sim 11.8$.
Since the progenitors of more massive present-day halos reach this characteristic mass at earlier cosmic times, the AGN-dominated phase also begins at higher redshifts in these systems.

This result also helps explain why the $10^{12.0}$--$10^{12.5}\,M_\odot$ bin remains below $\dot{E}_{\rm AGN}/\dot{E}_{\rm SN} = 1$.
Because lower-mass halos are more numerous, the median present-day halo mass in this bin is $\sim 10^{12.1}\,M_\odot$, below the characteristic mass for entering the AGN-dominated phase.
These galaxies therefore lie near the transition between SN- and AGN-dominated feedback, suggesting that both feedback mechanisms can contribute to regulating star formation even at $z = 0$.

Overall, these results suggest that the relative energetic importance of AGN and SN feedback is primarily governed by halo mass, with AGN feedback becoming dominant above a characteristic halo mass of $M_{200\rm c}\sim10^{12.3}\,M_\odot$, while still contributing to the suppression of star formation below this threshold.

\subsection{Cumulative BH energy and quenching} \label{sec:ebind}

In the previous section, we showed that AGN feedback can become energetically dominant over SN feedback in massive galaxies.
Here, we investigate whether the cumulative energy injected by AGN feedback is sufficient to suppress star formation, following the approach of \citet{chenQuenchingContestGalaxy2020} and \citet{zhangProbingCosmicBaryon2025a}.
Specifically, we compare the cumulative AGN feedback energy, $E_{\rm BH}$, with the gravitational binding energy of gas within the halo, $E_{\rm bind}$, defined as
\begin{equation}
    \begin{aligned}
        E_{\rm BH} &= \frac{\epsilon_r \epsilon_f}{1-\epsilon_r}\, M_{\rm BH} c^2, \\
        E_{\rm bind} &= \frac{1}{2} f_{\rm bary} M_{\rm vir} \frac{G M_{\rm vir}}{R_{\rm vir}},
    \end{aligned}
    \label{eq:ebh-ebind}
\end{equation}
where $M_{\rm vir}$ and $R_{\rm vir}$ are the virial mass and radius of the halo, respectively, and we adopt a baryon fraction of $f_{\rm bary} = 0.1$.

\citet{chenQuenchingContestGalaxy2020} showed that AGN feedback can trigger the transition from star-forming to quiescent galaxies 
when the central BH mass satisfies $M_{\rm BH} c^2 \simeq 400\, E_{\rm bind}$.
This condition corresponds to $E_{\rm BH} \simeq 6.7\, E_{\rm bind}$ for our adopted effective efficiency of $\epsilon_r \epsilon_f/(1-\epsilon_r) \simeq 0.017$.
Although the critical threshold may depend on the AGN feedback prescriptions and the treatment of gas heating and cooling in simulations, it provides a useful reference for assessing the role of AGN feedback in regulating star formation.
We therefore adopt $E_{\rm BH} = 6.7\,E_{\rm bind}$ as a reference threshold and examine whether it also distinguishes star-forming from quiescent galaxies in our CROCODILE simulation.

\begin{figure}[tp]
    \centering
    \includegraphics[width=\linewidth]{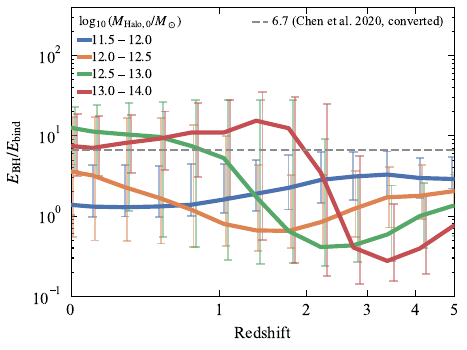}
    \caption{Redshift evolution of the ratio of the cumulative BH energy to the binding energy of the halo gas, $E_{\rm BH}/E_{\rm bind}$ (Equation~\ref{eq:ebh-ebind}), for the four halo mass bins (colors as in Figure~\ref{fig:bh-acc}). $E_{\rm BH}$ is computed from the median BH mass and $E_{\rm bind}$ from the median virial mass and radius of the main progenitors that host a BH in each bin. The dashed line marks the threshold $E_{\rm BH} = 6.7\,E_{\rm bind}$.}
    \label{fig:ebh-ebind-z}
\end{figure}

Figure~\ref{fig:ebh-ebind-z} shows the evolution of $E_{\rm BH}/E_{\rm bind}$ for the median progenitor of each halo mass bin. The ratio rises steeply and reaches the reference threshold for quenching at $z \sim 1$ and 2 for the median progenitor halo of $M_{\rm Halo,0}=10^{12.5 \text{--} 13}\,M_\odot$ and $10^{13 \text{--} 14}\,M_\odot$, respectively,
as is also indicated in the bottom panel of Figure~\ref{fig:agn-vs-sn-feedback}. This timing comes shortly after AGN feedback dominates the energy injection rate. In the two less massive bins, the ratio remains below the threshold down to $z = 0$.
Our result is consistent with those presented by \citet{zhangProbingCosmicBaryon2025a}, who also showed that the AGN feedback is most effective for halo masses $10^{12.5 \text{--} 13.5}\,M_\odot$ in an earlier version of CROCODILE simulation.

\begin{figure}[t]
    \centering
    \includegraphics[width=\linewidth]{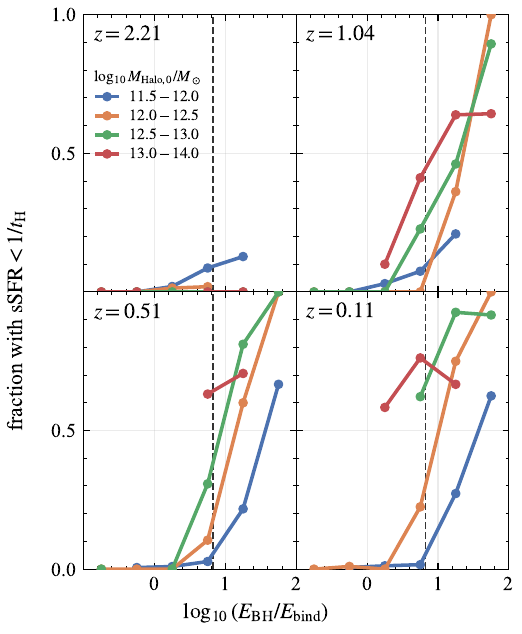}
    \caption{Fraction of quiescent galaxies ($\mathrm{sSFR} < 1/t_H$) as a function of $E_{\rm BH}/E_{\rm bind}$ at $z = 2.21$, $1.04$, $0.51$, and $0.11$, in bins of 0.5~dex for each halo mass bin (colors as in the legend). Bins with fewer than 10 galaxies are omitted, and satellites and galaxies with zero SFR are excluded. The vertical dashed line marks the threshold $E_{\rm BH} = 6.7\,E_{\rm bind}$.}
    \label{fig:ebh-ebind-perhalo}
\end{figure}

We classify the central galaxies by their specific SFR, $\mathrm{sSFR} = \dot{M}_\ast/M_\ast$, where $\dot{M}_\ast$ is the SFR of the central galaxy, calculated from all the gas particles that belong to it, and $M_\ast$ is the stellar mass within twice the stellar half-mass radius. We refer to galaxies with $\mathrm{sSFR} \ge 1/t_H$ as star-forming and the other galaxies as quiescent, where $t_H$ is the Hubble time at the redshift of the galaxy. 
Figure~\ref{fig:ebh-ebind-perhalo} shows the fraction of quiescent galaxies as a function of $E_{\rm BH}/E_{\rm bind}$ at four epochs, for each halo mass bin. In every halo mass bin, the fraction of quiescent galaxies rises steeply around $E_{\rm BH}/E_{\rm bind} = 6.7$, with some dependence on the halo mass. Generally, the quiescent fraction increases as the halo mass increases.

\section{Discussion} \label{sec:discussion}

\subsection{When does AGN feedback act in a model with calibrated BH growth?} \label{sec:disc-timing}

In CROCODILE, the transitions between SN- and AGN-regulated growth occur at nearly fixed halo masses rather than at fixed redshifts: in all bins that reach them, rapid BH growth begins at $M_{200\mathrm{c}} \simeq 10^{11.8}\,M_\odot$, and AGN dominance in the energy injection rates and the converted threshold of \citet{chenQuenchingContestGalaxy2020} follow at $\simeq 10^{12.2}$--$10^{12.4}\,M_\odot$. Their epochs differ because the progenitors of more massive halos reach these masses earlier, which produces the downsizing of mass scales for the onset timing. The same mass scale appears in the SHMR at $z = 0$, which departs from that of the NoBH run above $M_{200\mathrm{c}} \simeq 10^{11.7}$--$10^{11.8}\,M_\odot$ (Figure~\ref{fig:shmr}). The less massive bins stop short of the later transitions because their halos do not grow massive enough (Section~\ref{sec:energy}).

Globally, the BHs begin to reduce the cosmic SFRD only around its peak at $z \simeq 2.2$ in our Fiducial run (Figure~\ref{fig:sfrd}). 
Using the IllustrisTNG model, \citet{pillepichSimulatingGalaxyFormation2018} showed that the BHs begin to reduce the cosmic SFRD at $z\sim4$ in comparison to a simulation without BHs, which is earlier than observed in CROCODILE.

In EAGLE, which uses the same AGN feedback scheme, AGN supply most of the injected feedback energy in halos above $10^{12}\,M_\odot$ at all redshifts \citep{mitchellGalacticOutflowRates2020}, comparable to our mass for AGN dominance, and \citet{bowerDarkNemesisGalaxy2017} associated the transition to AGN-regulated growth with a critical halo mass of $\sim 10^{12}\,M_\odot$ and a stellar mass of $\sim 3 \times 10^{10}\,M_\odot$, close to our stellar masses of $\simeq (1.7$--$2.5) \times 10^{10}\,M_\odot$ at AGN dominance. Across simulations, however, the halo mass at which AGN take over from SNe ranges from $\sim 10^{11}$ to $\sim 10^{12.7}\,M_\odot$ \citep{weinbergerSupermassiveBlackHoles2018, daviesQuenchingMorphologicalEvolution2020, orenCosmicBaryonCycle2026}, depending on the AGN model and on whether thermal-mode AGN energy is counted. Our median ratio exceeds unity when more than half of the galaxies are AGN-dominated, as in \citet{orenCosmicBaryonCycle2026}; summing the energy injection rates over all galaxies in a bin instead, which is closer to the average energy rates of \citet{weinbergerSupermassiveBlackHoles2018} and \citet{mitchellGalacticOutflowRates2020}, moves AGN dominance to earlier times and lower masses (Section~\ref{sec:energy}).

Two ingredients of our model may contribute to the late influence of the BHs. First, the SN energy per unit stellar mass at low metallicity is several times higher than in EAGLE and IllustrisTNG. Stronger stellar feedback suppresses BH growth and shifts the activation of AGN feedback to more massive halos \citep{medlockQuantifyingBaryonicFeedback2025}, and \citet{weinbergerSupermassiveBlackHoles2018} suggested that more efficient early stellar feedback could delay BH growth in IllustrisTNG. Second, the angular-momentum-limited accretion with $C_{\rm visc} = 100\pi$, 50 times the EAGLE value, delays BH growth until the host has grown \citep{crainEAGLESimulationsGalaxy2015}. The comparison with the ON24 run (Figure~\ref{fig:BH-stellar}) shows that a larger $C_{\rm visc}$ delays BH growth further; at $z \simeq 0.1$, this difference is mainly due to $C_{\rm visc}$ rather than to the sound speed (Appendix~\ref{ape:update}).

\subsection{Energy condition for quenching} \label{sec:disc-quench}

The median tracks cross the converted threshold when AGN feedback becomes dominant, and individual galaxies leave the main sequence at or after this crossing (Section~\ref{sec:ebind}). These results are broadly consistent with the threshold that \citet{chenQuenchingContestGalaxy2020} inferred from observed galaxies. Similar energetic conditions have been found in other simulations. In EAGLE, Milky Way-mass halos whose BHs have injected more than $\sim 10\,E_{\rm bind}$ are gas-poor \citep{oppenheimerFeedbackSupermassiveBlack2020}, and the expulsion of circumgalactic gas facilitates quenching in both EAGLE and IllustrisTNG \citep{daviesQuenchingMorphologicalEvolution2020}; in IllustrisTNG, the sSFR drops once the energy injected by kinetic BH winds exceeds the binding energy of the gas within the galaxy \citep{terrazasRelationshipBlackHole2020}. In all of these cases, the cumulative energy released by the BH, which is traced by its mass, rather than its current accretion rate, determines galaxy quenching epoch, in line with the finding that BH mass is the best predictor of quiescence \citep{terrazasQuiescenceCorrelatesStrongly2016, piotrowskaQuenchingStarFormation2022, bluckFundamentalSignatureStar2023}. In our simulation, the threshold marks the beginning rather than the end of quenching: most galaxies just above it are not quenched, and about half of the galaxies are quenched only at $E_{\rm BH} \gtrsim 40\,E_{\rm bind}$ (Section~\ref{sec:ebind}).

The $10^{12.0}$--$10^{12.5}\,M_\odot$ bin shows that AGN feedback need not dominate the energy injection to affect star formation. In this bin, the median ratio of the AGN to SN energy injection rates stays below unity and the median cumulative BH energy stays below the threshold, yet the BHs reduce the SFR at $z = 0$ to one-third of that in the NoBH run, and more than a third of the central galaxies lie above the threshold at $z = 0.11$ (Section~\ref{sec:ebind}). AGN feedback in our model heats gas to $\Delta T_{\rm AGN} = 10^{8.5}$~K, whereas SN-driven winds are prone to large radiative losses \citep{chenQuenchingContestGalaxy2020}, so that the ratio of the energy injection rates is not a direct measure of the relative impact of the two channels.

These results support a three-phase sequence for the median evolution of central galaxies in halos above $10^{12.5}\,M_\odot$: SN-dominated evolution with BHs close to the seed mass, rapid BH growth, and AGN-dominated evolution. The phases resemble the stellar-feedback-regulated, rapid-growth, and AGN-feedback-regulated phases of BH growth found in EAGLE \citep{bowerDarkNemesisGalaxy2017, mcalpineRapidGrowthPhase2018}. Halos that do not grow massive enough remain in the earlier phases. those of $10^{12.0}$--$10^{12.5}\,M_\odot$ reach only the rapid-growth phase by $z = 0$, and the median halo of $10^{11.5}$--$10^{12.0}\,M_\odot$ remains in the first phase.

\subsection{Quenched fraction of galaxies} \label{sec:disc-qf}

\begin{figure}[t]
    \centering
    \includegraphics[width=\linewidth]{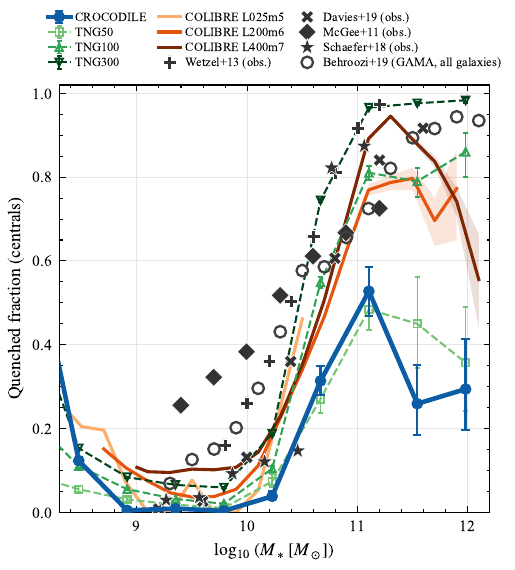}
    \caption{
        Quenched fraction of central galaxies, classified by $\mathrm{sSFR} < 0.2/t_{\rm H}(z)$, at $z \simeq 0.1$ in our simulation and at $z = 0$ in TNG50, TNG100, and TNG300, for which we use the total stellar mass and SFR from the public catalogs. Error bars show the $1\sigma$ binomial intervals. The COLIBRE curves are taken from \citet{chaikinEvolutionGalaxyStellar2025} (shaded bands show their 1$\sigma$ error). Dark symbols show observations of central galaxies compiled by \citet{donnariQuenchedFractionsIllustrisTNG2021} \citep{wetzelGalaxyEvolutionGroups2013, daviesGAMAEnvironmentalQuenching2019, mcgeeDawnRedStar2011, schaeferSAMIGalaxySurvey2019}, whose quenched definitions differ between surveys, and open circles show all galaxies in GAMA \citep{behrooziUNIVERSEMACHINECorrelationGalaxy2019}.
    }
    \label{fig:qf-centrals}
\end{figure}

Figure~\ref{fig:qf-centrals} shows the quenched fraction of central galaxies at $z \simeq 0.1$ in our simulation, together with observations and other simulations. In our simulation, nearly all central galaxies below $10^{10}\,M_\odot$ are star-forming, and the quenched fraction rises at higher masses, as observed. The rise is too weak, however. The quenched fraction reaches only $\simeq 0.5$ at $10^{11}\,M_\odot$ and stays at $\simeq 0.3$ above $10^{11.5}\,M_\odot$, whereas most of the observed central galaxies are quenched there, with fractions of $\gtrsim 0.7$. Our simulation therefore does not quench enough massive galaxies.

The other simulations do not reproduce the observed quenched fraction perfectly either: several of the simulations compared by \citet{donnariQuenchedFractionsIllustrisTNG2021} fall short of the observations at the massive end, which remains a challenge for galaxy formation simulations in general. Our simulation includes only thermal AGN feedback, and implementing kinetic AGN feedback is our future work.

\section{Summary and conclusions} \label{sec:summary}

We have studied when and how AGN feedback takes over from SN feedback in the cosmological hydrodynamical simulation CROCODILE, in which the BH accretion model is calibrated so that the median relation between BH mass and galaxy stellar mass lies within the observed region and the SN energy budget depends on metallicity and redshift through a top-heavy IMF and hypernovae. We followed the main progenitors of the central galaxies of 1751 halos with $10^{11.5} \le M_{\rm Halo,0}/M_\odot \le 10^{14}$ at $z = 0$, compared the AGN and SN energy injection rates along their histories, and isolated the effect of the BHs by comparison with a run without BHs. Our main conclusions are as follows.

\begin{enumerate}
    \item With $C_{\rm visc} = 100\pi$ and the updated sound speed in the Bondi rate, the median BH mass--stellar mass relation at $z \simeq 0.1$ lies within the region spanned by local observations, whereas that of the original CROCODILE run of ON24 lies near and partly below its lower edge (Figure~\ref{fig:BH-stellar}).

    \item The BHs in halos above $10^{12}\,M_\odot$ grow in two stages: they stay close to the seed mass until the host reaches a characteristic mass and then grow rapidly above a certain central stellar surface density, broadly consistent with that found in simulations without AGN feedback \citep{byrneStellarFeedbackregulatedBlack2023}. The onset occurs at a nearly common halo mass of $M_{200\mathrm{c}} \simeq 10^{11.7}$--$10^{11.9}\,M_\odot$, at $M_\ast \simeq 10^{9.5}$--$10^{9.9}\,M_\odot$, and at $\log_{10}[\Sigma_\ast^{1\,\mathrm{kpc}}/(M_\odot\,\mathrm{kpc}^{-2})] \simeq 8.6$--$9.2$ (Figure~\ref{fig:bh-growth} and Table~\ref{tab:onset}).

    \item The BHs begin to reduce the cosmic SFRD detectably only below $z \simeq 2.2$, around its peak and later than in IllustrisTNG; by $z = 0$, the reduction reaches a factor of $\simeq 2.8$. At $z = 0$, they reduce the stellar-to-halo mass ratio above $M_{200\mathrm{c}} \simeq 10^{11.7}$--$10^{11.8}\,M_\odot$, by a factor of $\simeq 3$ at $10^{13}\,M_\odot$ (Figures~\ref{fig:sfrd} and \ref{fig:shmr}).

    \item Like the onset, the subsequent transitions occur at nearly fixed halo masses. In the $10^{12.5}$--$10^{13.0}$ and $10^{13.0}$--$10^{14.0}\,M_\odot$ bins, the ratio of the AGN to SN energy injection rates of the typical central galaxy rises steeply after the onset, exceeds unity when the halos reach $M_{200\mathrm{c}} \simeq 10^{12.2}$--$10^{12.3}\,M_\odot$, at $z \simeq 1.2$ and $2.1$, respectively, and then settles at nearly constant values of $\simeq 5$--$15$ (Figure~\ref{fig:agn-vs-sn-feedback}). The epochs differ between bins because more massive halos reach these masses earlier.

    \item AGN feedback need not dominate the energy injection to suppress star formation. In the $10^{12.0}$--$10^{12.5}\,M_\odot$ bin, whose halos reach only $M_{200\mathrm{c}} \simeq 10^{12.1}\,M_\odot$ by $z = 0$, the ratio saturates at $\simeq 0.25$, yet the BHs reduce the SFR at $z = 0$ to one-third of that in the NoBH run. In the $10^{11.5}$--$10^{12.0}\,M_\odot$ bin, 74 per cent of the halos host BHs that grow by less than 0.5~dex, and the median ratio remains below $10^{-2}$.

    \item In the two most massive bins, the median BH energy reaches the threshold inferred by \citet{chenQuenchingContestGalaxy2020}, converted to our efficiency, $E_{\rm BH} \simeq 6.7\,E_{\rm bind}$ of the median halo, within about one snapshot interval of the epoch at which AGN feedback overtakes SN feedback. For individual galaxies, crossing this threshold precedes or accompanies the departure from the star-forming main sequence in nearly all cases, and the fraction of galaxies below the main sequence rises steeply as $E_{\rm BH}$ increases from $\simeq 3$ to $\simeq 15\,E_{\rm bind}$ (Figure~\ref{fig:ebh-ebind-perhalo}). About half of the galaxies are quenched only for $E_{\rm BH} \gtrsim 40\,E_{\rm bind}$.
\end{enumerate}

For the median tracks of halos with present-day FoF masses above $10^{12.5}\,M_\odot$, these results support a three-phase sequence of SN-dominated evolution with BHs close to the seed mass, rapid BH growth, and AGN-dominated evolution in which central galaxies leave the star-forming main sequence, with the transitions set by the growth of the halo to $M_{200\mathrm{c}} \simeq 10^{11.8}$ and $\simeq 10^{12.2}$--$10^{12.4}\,M_\odot$. In a model whose BH masses are consistent with the observed ones, these transitions occur at $z \lesssim 3.2$ and progressively later in less massive halos. Testing how they depend on the BH accretion model and on the SN energy budget, and measuring the central structure at higher resolution, are natural next steps.


\section*{Acknowledgment}
DN is grateful to Kazuki Tomaru and Kenji Kihara for their support with numerical and research methods. 
This work used computational resources provided by the SQUID at the D3 Center of the University of Osaka, through the HPCI System Research Project (Project IDs: hp240141, hp250119, hp260040). 
KN acknowledges support from JSPS KAKENHI grants 24H00002, 24H00241, JP25K01032, and the JSPS International Leading Research (ILR) project, JP22K21349. 
KN also acknowledges support from the Kavli IPMU, the World Premier Research Center Initiative (WPI), UTIAS, and the University of Tokyo. YO acknowledges support from the Graduate School of Science at the University of Osaka.

\paragraph{Software}
The authors used Claude (Anthropic) to assist with English writing, code refinement, figure preparation, and verification of data analysis. All AI-assisted work was reviewed by the authors.

\appendix


\section{Update to the CROCODILE simulation} \label{ape:update}
The Fiducial and NoBH runs analyzed in this work were performed with a modified version of \textsc{gadget4-osaka}, which introduces several improvements over the ON24 version \citep{okuOsakaFeedbackModel2024b}. The most significant update concerns the sound speed entering the Bondi accretion rate (Equation~\ref{eq:bondi}).

In the ON24 code, the sound speed was always computed from the effective equation of state (EoS) adopted in the EAGLE project, i.e., $c_s^{\mathrm{EoS}} = \sqrt{\gamma k_B T_\mathrm{eos} / (\mu_a m_p)}$, where $\gamma = 5/3$ is the adiabatic index, $k_B$ is the Boltzmann constant, $\mu_a = 1.2285$ is the mean molecular weight of primordial atomic gas, $m_p$ is the proton mass, and $T_\mathrm{eos} = 8 \times 10^3\ \mathrm{K}\ (n_{\rm H} /0.1\ \mathrm{cm}^{-3})^{1/3}$ is the temperature corresponding to the Jeans-limiting EoS, $P \propto \rho^{4/3}$ \citep{schayeRelationSchmidtKennicutt2008, schayeEAGLEProjectSimulating2015}. 
In the EAGLE simulation, this effective EoS is applied to gas with the number density above the metallicity-dependent threshold at $n_{\rm H}^*\sim0.1\,{\rm cm}^{-3}$ as a pressure floor, representing the effective pressure of the unresolved multiphase ISM.

In the ON24 code, however, $c_s^{\mathrm{EoS}}$ was always used to compute the sound speed of the gas around the BH, even when the BH was located in a low-density region. Because $T_\mathrm{eos}$ decreases with decreasing density, this treatment substantially underestimates the sound speed of hot, diffuse gas, such as gas heated by preceding SN or AGN feedback events. In the angular-momentum-limited regime, $C = C_{\rm visc}^{-1}(c_s/v_\phi)^3 < 1$, the factor $c_s^3$ cancels the $c_s^{-3}$ dependence of the Bondi rate for $v_{\rm BH} \ll c_s$, so that the accretion rate, $\simeq 4\pi G^2 M_{\rm BH}^2 \rho/(C_{\rm visc} v_\phi^3)$, does not depend on $c_s$. The underestimated sound speed matters for hot gas whose true sound speed satisfies $c_s > C_{\rm visc}^{1/3} v_\phi$. Such gas is pressure supported and should accrete at the Bondi rate, $4\pi G^2 M_{\rm BH}^2 \rho/c_s^3$. Because the ON24 code underestimates its sound speed, it instead treats this gas as limited by angular momentum and assigns it the rate $4\pi G^2 M_{\rm BH}^2 \rho/(C_{\rm visc} v_\phi^3)$, which is higher than the Bondi rate by a factor of $c_s^3/(C_{\rm visc} v_\phi^3)$.

To address this issue, in this paper, we revise our code to take the sound speed as the maximum of the EoS-based value and the kernel-weighted sound speed of the gas surrounding the BH, $c_s = \max\!\left(c_s^{\mathrm{EoS}}, c_s^{\mathrm{gas}}\right)$. For cold, dense, star-forming gas, the EoS-based value still acts as an effective floor, and accretion of rotationally supported gas remains unchanged. For hot, pressure-supported gas, the physical sound speed is used, and the accretion rate is reduced to the Bondi rate. This modification suppresses spurious accretion of hot gas in underdense regions. Together with this modification, we recalibrated the viscosity parameter to $C_{\rm visc} = 100\pi$, half the value of \citet{okuOsakaFeedbackModel2024b}. With this value, the median BH mass--stellar mass relation at $z \simeq 0.1$ lies within the region spanned by the local observations compiled by \citet{habouzitSupermassiveBlackHoles2021} (Section~\ref{sec:runs} and Figure~\ref{fig:BH-stellar}). In a test run with the updated sound speed and $C_{\rm visc} = 200\pi$, the median BH mass at fixed stellar mass at $z \simeq 0.1$ differs from that of the ON24 run by 0.05~dex on average and by at most 0.35~dex at $M_\ast \ge 10^{9.5}\,M_\odot$, whereas lowering $C_{\rm visc}$ to $100\pi$ raises it by 0.44~dex on average. The change in sound speed alone, therefore, has little effect on the BH mass--stellar mass relation at low redshift, and the shift seen in Figure~\ref{fig:BH-stellar} is mainly caused by the lower $C_{\rm visc}$.

\bibliography{references}{}
\bibliographystyle{aasjournal}

\end{document}